\documentclass[reprint,superscriptaddress,aps,twocolumn,showpacs]{revtex4-2}
\usepackage{amssymb}
\usepackage{amsmath}
\usepackage[dvips]{graphicx}
\usepackage{hyperref}
\usepackage{braket,mleftright}
\usepackage{xcolor}
\usepackage{bm}
\usepackage{slashed}

\newcommand{\pvec}[1]{\bm{#1}\mkern2mu\vphantom{#1}}

\allowdisplaybreaks

\begin{document}
	
	\twocolumngrid
	
	\title{Helicity amplitudes of $N(1680)$ and $N(1720)$ resonances in $p\gamma^*\to N^*$ process}
	
	\author{A. Kaewsnod}
	\email[]{a.kaewsnod@gmail.com}
	\author{K. Xu}
	\author{Z. Zhao}
	\author{W.~Sreethawong}	
	\author{K.~Khosonthongkee}
	\author{A.~Limphirat}
	\email[]{ayut@g.sut.ac.th}	
	\author{Y. Yan}
	\email[]{yupeng@g.sut.ac.th}
	\affiliation{School of Physics and Center of Excellence in High Energy Physics and Astrophysics, Suranaree University of Technology, Nakhon Ratchasima 30000, Thailand}
	
	\date{\today}
	
	\begin{abstract}
		We investigate the $p\gamma^* \to N(1680)$ and $N(1720)$ electromagnetic transitions. The helicity amplitudes ($A_{1/2}$, $A_{3/2}$, $S_{1/2}$) are evaluated by explicitly incorporating both the constituent quark-core and meson-cloud contributions, where the chiral quark model is applied for the meson-quark interaction and the meson-loop diagram is regularized via the Pauli-Villars method. It is found that the meson-cloud contribution accounts for about half the total amplitudes at small $Q^2$ values. Fitting the model results to experimental electroproduction data reveals different spatial structures for the two resonances. For the $N(1680)$, the symmetric $L=2$ configuration appears dominant, whereas the $N(1720)$ exhibits a nearly equal mixture of symmetric and mixed-symmetric $L=2$ components. The mixed-symmetry component is essential for reproducing the $N(1720)$ low-$Q^2$ data. Our results underscore the critical roles of meson clouds and spatial configurations in understanding baryon structures.
	\end{abstract}
	
	\maketitle
	
	\section{Introduction}
	Light baryon spectroscopy is a key tool to study the internal structure and dynamics of nucleons, which are governed by non-perturbative QCD \cite{Klempt2010}. Nucleon excited states do not appear as isolated lines. Instead, they form broad, strongly overlapping distributions in scattering data \cite{Burkert2022}. This requires partial wave analysis and advanced theoretical models to identify them properly \cite{Klempt2010}. Theoretical predictions of the excitation spectrum often use constituent quark models, lattice QCD, and holographic QCD to explain the various baryon states \cite{Eichmann2022}.
	
	The $N(1680)$ is a well-established higher-mass nucleon resonance with $J^P = 5/2^+$ \cite{Klempt2010}. Hard-wall and soft-wall holographic QCD models identify it as an $L=2$ orbital excitation, predicting it to be degenerate with the $N(1720)$ state \cite{deTeramond2024}. The $N(1680)$ strongly contributes to several photoproduction channels \cite{Thiel2022}. In vector meson photoproduction, quark models and CLAS partial wave analyses show dominant $N(1680)$ contributions near the $\omega$ threshold \cite{Zhao_QuarkModel, CLAS_omega, Thiel2022}. Additionally, multi-meson photoproduction experiments show clear signatures of the $N(1680)$ as an intermediate state in cascade decays, especially in Dalitz plots for the $p\pi^0\pi^0$ final state \cite{Thiel2022}.
	
	The $N(1720)$ is another important resonance with $J^P = 3/2^+$ \cite{Klempt2010}. It is often studied alongside the $N(1680)$ in single and multi-meson photoproduction \cite{Burkert2022}. In $\eta$ photoproduction, it affects the cross section and has a branching ratio of $1-5\%$ to the $N\eta$ channel \cite{Huang_eta, Thiel2022}. It also plays a large role in strangeness photoproduction \cite{Roenchen2022}. High-precision data help constrain its photocouplings, and dynamical coupled-channel analyses show significant shifts in the $N(1720)$ parameters when fitting new polarization observables \cite{JuBo_strangeness, Zachariou2020, Roenchen2022}. Also, effective Lagrangian approaches and quark models confirm its dominant role in $\omega$ photoproduction \cite{Zhao_QuarkModel, Thiel2022}.
	
	To fully understand the structure and dynamics of these resonances, we must include meson cloud effects \cite{Eichmann2016}.
	Constituent quarks offer a basic description of excitations, but they are dressed by a surrounding cloud of quarks and gluons \cite{Eichmann2022}.
	Meson cloud effects and meson-exchange forces between quarks are essential for describing baryon structure, especially at low momentum transfer and small quark masses \cite{Eichmann2016}. For many higher-lying states like the $N(1680)$ and $N(1720)$, constituent quark models only match experimental data quantitatively when meson cloud effects are explicitly included \cite{Eichmann2016}.
	
	Based on our previous work on photoproduction \cite{Kaewsnod2022a, Kaewsnod2022b, ptgv-jx85, m9gx-n2hr}, this study investigates the $p\gamma^* \to N^*$ transition for these resonances by calculating both the quark-core and meson-cloud contributions. Using the chiral quark model, we evaluate the $A_{1/2}$, $A_{3/2}$, and $S_{1/2}$ helicity amplitudes by coupling the photon to the constituent quarks in the impulse approximation and to the meson field. The transition matrix elements consist of the bare quark-core transition, leading-order meson loops, and meson-in-flight exchange mechanisms. Effective chiral Lagrangians govern the interactions of these hadronic loops with the pion and photon fields. To handle the ultraviolet divergences in the meson-loop integrals, we apply Pauli-Villars regularization to remove quadratic and logarithmic infinities. This yields finite physical results consistent with the momentum cutoff of the model.
	
	The manuscript is organized as follows. Section II details the theoretical formalism, establishing the baryon wave functions and evaluating the electromagnetic transition amplitudes for the isolated quark-core and meson-cloud processes. Section III presents our numerical results for the helicity amplitudes, comparing theoretical predictions with experimental data to assess the impact of the meson cloud. Finally, Section IV summarizes our findings. Comprehensive mathematical details regarding the Pauli-Villars regularization are reserved for the Appendix.

	\section{\label{sec:WF}Proton and resonances in a Three-Quark Model}
	
	The algebraic structure of the proton, as well as the $N(1680)$ and $N(1720)$ baryon resonances, is governed by the product of standard flavor, spin, and color symmetries: $SU_f(3) \otimes SU_s(2) \otimes SU_c(3)$.
	Within the constituent three-quark model, the quark-core wave functions for the positive-parity states of the proton and these resonances are given by:
	\begin{alignat}{3}
		&\Psi_p&=&\, \frac{1}{\sqrt 2}\psi^{S}_{p,0}\left( \chi^\lambda\phi^\lambda+\chi^\rho\phi^\rho\right)\psi^c,  \nonumber\\
		&\Psi_{N^*}&=&\,\bigg[  \, B\,\frac{1}{\sqrt 2} \psi^{S}_{N^*,2} \otimes\left(\chi^\lambda\phi^\lambda+\chi^\rho\phi^\rho \right)\nonumber \\
		&&&+ C\,\frac{1}{2} \Big( \psi^{\lambda}_{N^*,2} \otimes \left(\chi^\rho\phi^\rho-\chi^\lambda\phi^\lambda \right)\nonumber\\
		&&&\qquad\;+ \psi^{\rho}_{N^*,2} \otimes \left(\chi^\lambda\phi^\rho+\chi^\rho\phi^\lambda \right) \Big) \bigg] \psi^c.
		\label{eq:baryon WF}
	\end{alignat}
	Here, $\psi_{\text{color}}^\alpha$ represents the color wave functions, while $\chi^\alpha$ and $\phi^\alpha$ denote the fundamental spin and flavor wave functions of symmetry type $\alpha$, respectively.
	The spatial wave functions $\psi^{\alpha}_{X,L}$ describe the $X$ baryon with orbital angular momentum $L$ and permutation symmetry $\alpha$, where $\alpha \in \{S, A, \lambda, \rho\}$ corresponds to symmetric, anti-symmetric, mixed-symmetric ($\lambda$-type), or mixed-antisymmetric ($\rho$-type) states.
	The $N^*$ wave function is normalized with 
	\begin{align}
		B^2 + C^2 = 1.
	\end{align}
	
	The spatial wave functions for the proton and $N^*$ baryons are represented in a harmonic oscillator basis in Jacobi coordinates, as detailed in Refs.~\cite{PhysRevC.100.065207,PhysRevD.101.076025}.
	We have
	\begin{align}\label{eq:spatial WF}
		\psi^S_{p,0} = &\ \sum_{N=0,2,4,\dots} a_N \, \Psi_{N00}^S,\nonumber\\
		\psi^{S}_{N^*,2} = &\ \sum_{N=2,4,6,\dots} b_N \, \Psi_{N2M}^{S}\nonumber\\
		\psi^{\lambda/\rho}_{N^*,2} = &\ \sum_{N=2,4,6,\dots} c_N \, \Psi_{N2M}^{\lambda/\rho},\\ \nonumber
	\end{align}
	with the normalization conditions
	
	\begin{align}
		\sum_{N=0,2,4,\dots} \left(a_N\right)^2 &= 1,\nonumber\\\nonumber\\
		\sum_{N=2,4,6,\dots} \left(b_N\right)^2 &= \sum_{N=2,4,6,\dots} \left(c_N\right)^2 = 1.
	\end{align}
	Here, $\Psi_{NLM}^{\alpha}$ represents the harmonic oscillator basis in Jacobi coordinates, with $N$ as the principal quantum number, $L$ as the angular momentum, and $M$ as the angular momentum projection.
	The expansion coefficients of the proton spatial wave function, $\psi^S_{p,0}$, are obtained by fitting its electric form factor ($G_E$) to experimental data, as detailed in Ref.~\cite{Kaewsnod2022a}. The basis of the spatial wave function is shown in Ref.~\cite{ptgv-jx85}
	In this work, we simultaneously fit the $N^*$ spatial wave function components, $\psi^S_{N^*,2}$ and $\psi^{\lambda/\rho}_{N^*,2}$, to the experimental data for the helicity amplitudes $A_{1/2}$, $A_{3/2}$, and $S_{1/2}$. 
	The results are presented in Section \ref{sec:Result}.
	
	We compute the helicity amplitudes $A_{1/2}$, $A_{3/2}$, and $S_{1/2}$ in the resonance rest frame using the quark-core wave functions above. The amplitudes are defined by
	\begin{widetext}
		\begin{alignat}{5}
			\label{eq:helicity}
			&A_{1/2}&&=&&\
			\sum\dfrac{3}{\sqrt{2K}}\int \prod_{i=1}^3 d\bm{p}_i d\pvec{p}_i'\ \Psi_{N^*}(\bm{p}_1',\bm{p}_2',\bm{p}_3';S_z'=\tfrac{1}{2})\left(T_{QC}^++T_{MF}^+ +T_{MC}^+ \right)\Psi_p(\bm{p}_1,\bm{p}_2,\bm{p}_3,S_z=-\tfrac{1}{2}),\nonumber\\
			&A_{3/2}&&=&&\ \sum\dfrac{3}{\sqrt{2K}}\int \prod_{i=1}^3 d\bm{p}_i d\pvec{p}_i'\ \Psi_{N^*}(\bm{p}_1',\bm{p}_2',\bm{p}_3',S_z'=\tfrac{3}{2})\left(T_{QC}^+ +T_{MF}^+ +T_{MC}^+ \right)\Psi_p(\bm{p}_1,\bm{p}_2,\bm{p}_3,S_z=\tfrac{1}{2}),\nonumber\\
			&S_{1/2}&&=&&\ \sum\dfrac{3}{\sqrt{2K}}\int \prod_{i=1}^3 d\bm{p}_i d\pvec{p}_i'\ \Psi_{N^*}(\bm{p}_1',\bm{p}_2',\bm{p}_3',S_z'=\tfrac{1}{2})\left(T_{QC}^0 +T_{MF}^0 +T_{MC}^0 \right)\Psi_p(\bm{p}_1,\bm{p}_2,\bm{p}_3,S_z=\tfrac{1}{2}).\nonumber\\
		\end{alignat}
	\end{widetext}
	The symbol $\sum$ serves as a shorthand for summing over all spin, flavor, and color indices of the three-quark states. The factor of 3 accounts for the identical contributions from the three equivalent active quark lines.
	Here, $\Psi_{N^*}(\bm{p}_1',\bm{p}_2',\bm{p}_3';S_z')$ and $\Psi_p(\bm{p}_1,\bm{p}_2,\bm{p}_3,S_z)$ are the three-quark wave functions in momentum space for the final $N^*$ resonance and the initial proton. $S_z'$ and $S_z$ are their spin projections along the z-axis.
	The real photon momentum $K$ and the photon polarization vector $\epsilon^\lambda_\mu(k)$ are evaluated as:
	\begin{gather}
			K=\frac{M_{N^*}^2-M_p^2}{2M_{N^*}}, \nonumber\\
			\epsilon^+_\mu=\left(0,-\frac{1}{\sqrt{2}},-\frac{i}{\sqrt{2}},0\right), \quad
			\epsilon^0_\mu=\left(\frac{|\bm{k}|}{Q},0,0,\frac{\omega}{Q}\right), \nonumber\\
			k^\mu=(\omega,0,0,|\bm{k}|), \quad k^2=-Q^2.
	\end{gather}
	Here, $M_{N^*}$ and $M_p$ denote the rest masses of the $N^*$ resonance and the proton, respectively. The variable $k^\mu$ is the four-momentum of the virtual photon, where $\omega$ is the photon energy, $\bm{k}$ is its three-momentum, and $Q^2$ is the photon virtuality. 
	The superscript $\lambda$ designates the helicity, with $\lambda = 0$ indicating the longitudinal amplitude and $\lambda = +1$ indicating the transverse amplitude.
	Following the helicity formalism of Refs.~\cite{Dreschsel_1992, DRECHSEL1999145, Drechsel2007}, we calculate $S_{1/2}$ in Eq.~\eqref{eq:helicity} directly from the time component $J^0_{\mathrm{em}}$~\cite{Close1990, Warns1990, PhysRevC.86.065202}:
		\begin{equation}
			\frac{|\bm{k}|}{Q}\epsilon^0_\mu J^\mu_{\mathrm{em}} \to J^0_{\mathrm{em}}.
		\end{equation}
	The single-quark impulse approximation omits two-body exchange currents, so exact current conservation ($k_\mu J^\mu_{\mathrm{em}} = 0$) is not generally satisfied~\cite{Close1990}. Siegert's theorem relates the longitudinal current to the charge density through $J^z_{\mathrm{em}} = (\omega/|\bm{k}|) J^0_{\mathrm{em}}$~\cite{Siegert1937, PhysRevC.55.448}. Since two-body exchange-current contributions are generally smaller in the charge density than in the spatial current, calculating $S_{1/2}$ directly from $J^0_{\mathrm{em}}$ reduces the sensitivity to these omitted terms. Instead of using $J^0_{\mathrm{em}}$ in the $N^*$ rest frame, a parallel strategy is adopted in light-front quark models, where current conservation is invoked to extract $S_{1/2}$ solely from the interaction-independent ``good'' current component $J^+_{\mathrm{em}} = J^0_{\mathrm{em}} + J^z_{\mathrm{em}}$ at $k^+ = k^0 + k^z = 0$~\cite{Capstick:1994ne}.
	
	The dynamics governing the meson cloud are dictated by the effective Lagrangians of the chiral quark model \cite{Liu_2014}, written as:
	\begin{align}
		\mathcal{L}_{qq\pi} &= \frac{1}{2F} \partial_\mu \pi_i \bar{\psi} \gamma^\mu \gamma^5 \tau^i \psi, \nonumber\\ \mathcal{L}_{\pi\pi\gamma} &= -e \epsilon_{3jk} \pi_j \partial^\nu \pi_k A_\nu.
	\end{align}
	In these expressions, $\mathcal{L}_{qq\pi}$ describes the interaction between quarks and pions, where $F = 88$ MeV is the pion decay constant, $\tau^i$ represents the Pauli matrices in isospin space, and $\pi_i$ denotes the pion fields. The Lagrangian $\mathcal{L}_{\pi\pi\gamma}$ captures the interaction between the photon and pion fields, with $A_\nu$ acting as the photon field and $\epsilon_{3jk}$ as the Levi-Civita symbol that enforces the symmetry properties of the pion-photon interaction. To evaluate these meson-cloud contributions, we apply an empirical pion charge form factor:
	\begin{alignat}{1}
		F_{\pi\pi\gamma}(Q^2) = \frac{1}{1 + Q^2/\Lambda_{\gamma\pi\pi}^2}
	\end{alignat}
	using a cutoff parameter $\Lambda_{\gamma\pi\pi} = 0.732$ GeV. We consider only these leading-order processes; higher-order corrections are assumed to be suppressed and negligible.
	
	\begin{figure}[htbp!]
		\centering
		\setlength{\abovecaptionskip}{-5pt}
		\includegraphics[width=0.5\textwidth]{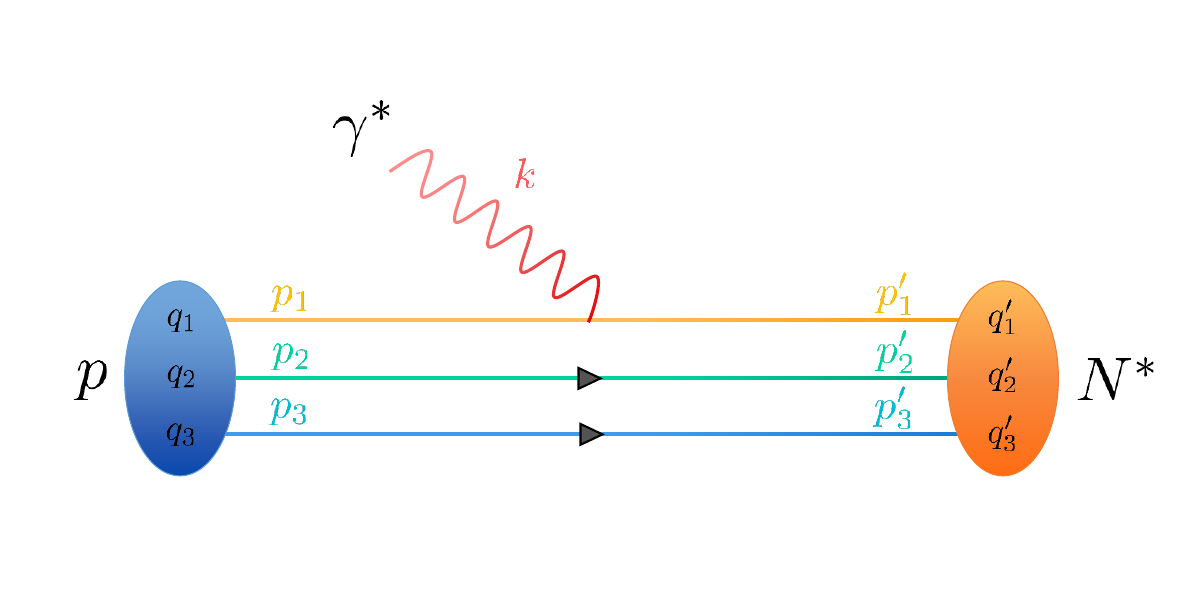}\\[-6ex]
		(a)\\[2ex]
		\includegraphics[width=0.5\textwidth]{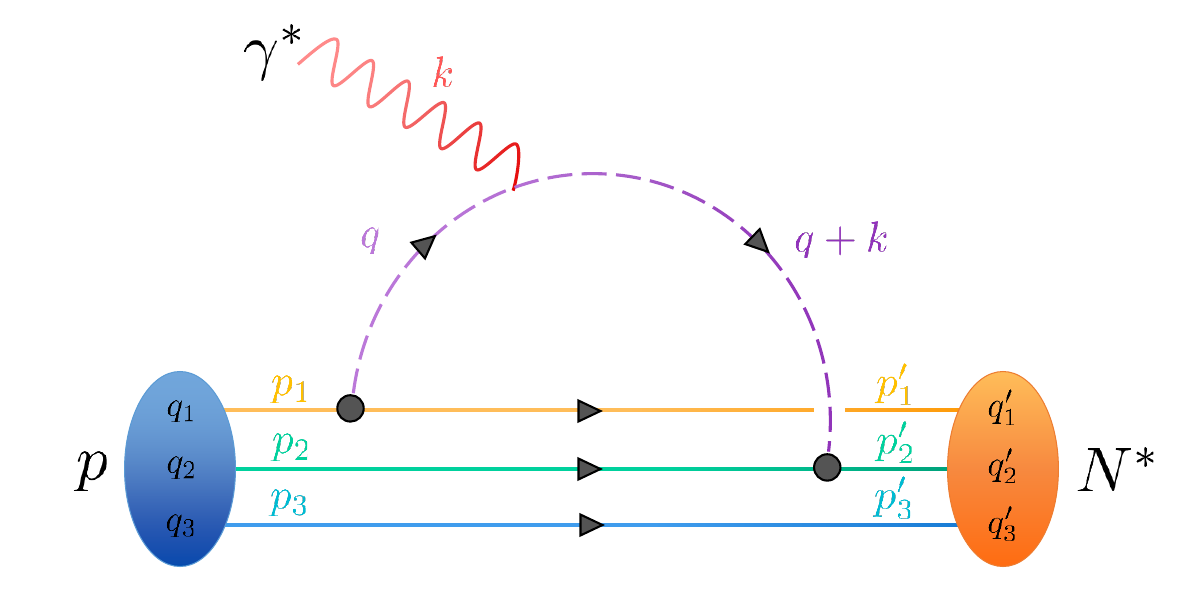}\\[-1ex]
		(b)\\[2ex]
		\includegraphics[width=0.5\textwidth]{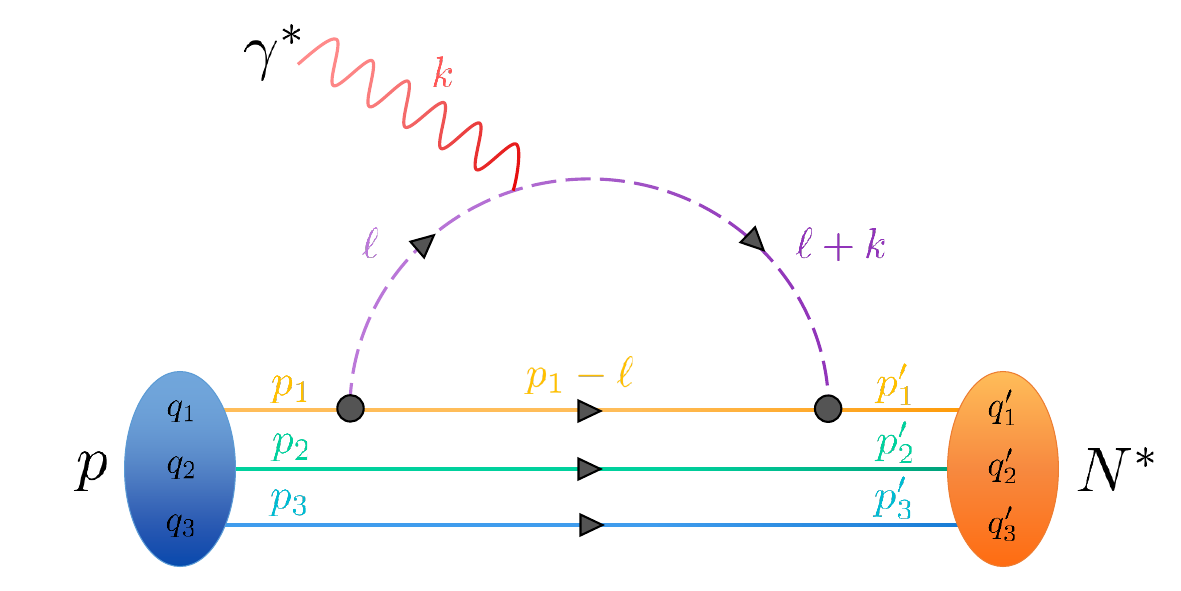}\\[-1ex]
		(c)\\[3ex]
		\caption{Photon interaction diagrams for the $p\gamma^* \to N^*$ transition: (a) quark-core (QC) interaction, where the photon couples directly to a constituent quark; (b) meson-in-flight (MF) interaction, where the photon couples to a virtual meson exchanged between two quarks; and (c) meson-loop (MC) interaction, where the photon couples to a virtual meson emitted and reabsorbed by the same quark.}
		\label{fig:diagrams}
	\end{figure}
	
	Building on these dynamics, the core interaction mechanisms are described by the transition amplitudes for the quark-core ($T_{QC}^\lambda$), meson-loop ($T_{MC}^\lambda$), and meson-in-flight ($T_{MF}^\lambda$) processes, shown schematically in Fig.~\ref{fig:diagrams}(a), (c), and (b), respectively, and written as
	\begin{align}
		T_{QC}^{\lambda}
		&=
		\Braket{q_2q_3|q_2'q_3'}\,
		\Bigl[Q_1\,
		\bar{u}_{s_1'}(p_1')\gamma^\mu u_{s_1}(p_1)\Bigr]\,
		\epsilon^\lambda_\mu(k),
		\\[1ex]
		T_{MF}^{\lambda}
		&=
		\Braket{q_3|q_3'}\,
		F_{\pi\pi\gamma}(Q^2)
		\nonumber\\
		&\quad\times
		\Bigl[
		\bar{u}_{s_1'}(p_1')\,
		V_{qq\pi,1}^{k}(q+k)\,
		u_{s_1}(p_1)
		\Bigr]
		\nonumber\\
		&\quad\times
		\Bigl[
		\bar{u}_{s_2'}(p_2')\,
		V_{qq\pi,2}^{j}(q)\,
		u_{s_2}(p_2)
		\Bigr]
		\nonumber\\
		&\quad\times
		\Bigl[
		D_\pi(q)\,
		D_\pi(q+k)\,
		\Gamma_{\pi\pi\gamma}^{\mu,jk}(q,q+k)
		\Bigr]\,
		\epsilon_\mu^\lambda(k),
		\\[1ex]
		\label{eq:TMC}
		T_{MC}^{\lambda}
		&=
		\int\frac{d^4\ell}{(2\pi)^4}\,
		\Braket{q_2q_3|q_2'q_3'}\,
		F_{\pi\pi\gamma}(Q^2)
		\nonumber\\
		&\quad\times
		\Bigl[
		\bar{u}_{s_1'}(p_1')\,
		V_{qq\pi}^{k}(\ell+k)\,
		S_F(p_1-\ell)\,
		V_{qq\pi}^{j}(\ell)\,
		u_{s_1}(p_1)
		\Bigr]
		\nonumber\\
		&\quad\times
		\Bigl[
		D_\pi(\ell)\,
		D_\pi(\ell+k)\,
		\Gamma_{\pi\pi\gamma}^{\mu,jk}(\ell,\ell+k)
		\Bigr]\,
		\epsilon_\mu^\lambda(k).
	\end{align}
	To simplify the notation, the constituent quark-pion vertex factor $V_{qq\pi}^a$, the pion propagator $D_\pi$, the intermediate quark propagator $S_F$, and the pion-photon vertex factor $\Gamma_{\pi\pi\gamma}^{\mu, jk}$ can be expressed in a general form for an arbitrary momentum $p$, specific external momenta $p_1$ and $p_2$, and isospin index $a$:
	\begin{alignat}{1}
	V_{qq\pi}^a(p) &= \frac{1}{2F} \slashed{p} \gamma^5 \tau^a,\nonumber\\
	D_\pi(p) &= \frac{i}{p^2 - m_\pi^2},\nonumber\\
	S_F(p) &= \frac{i(\slashed{p} + m)}{p^2 - m^2},\nonumber\\
	\Gamma_{\pi\pi\gamma}^{\mu, jk}(p_1, p_2) &= -i e \epsilon_{3jk} (p_1 + p_2)^\mu.
	\end{alignat}
	Within the transition amplitudes, $u_s(p)$ is the Dirac spinor with spin $s$ and momentum $p$, normalized such that $u^\dagger u = 1$. The internal loop momentum of the virtual pion in the meson-loop process is denoted by $\ell$, while $q$ represents the momentum of the exchanged virtual pion in the meson-in-flight process.
	
	The fundamental interaction mechanisms of the transition are captured by three main amplitudes. The amplitude $T^\lambda_{QC}$ represents the impulse approximation, where the photon interacts directly with a single active quark $i$ in the process $\gamma q_i \to q_i'$, corresponding to the quark-line diagram in Fig.~\ref{fig:diagrams}(a). In the expressions for both $T^\lambda_{QC}$ and the meson-loop transition $T^\lambda_{MC}$, the active participant is designated as the first quark ($i=1$), carrying electric charge $Q_1$. Consequently, the overlap factor $\Braket{q_2q_3\vert{}q_2'q_3'}$ identifies the other two quarks as non-interacting spectators. The term $T^\lambda_{MC}$ captures the process wherein the photon interacts with a virtual meson that is emitted and subsequently reabsorbed by this same active quark inside the proton, as shown in Fig.~\ref{fig:diagrams}(c).
		
	Conversely, $T^\lambda_{MF}$ describes the meson-in-flight transition, a related process where the virtual meson instead couples to a different quark within the proton, depicted in Fig.~\ref{fig:diagrams}(b). In this two-body interaction, the overlap $\Braket{q_3\vert{}q_3'}$ signifies that the third quark acts as the spectator while the other two exchange the virtual meson. For broader details regarding the electric form factor calculations, we refer to our previous work on the $N(1440)$ resonance \cite{Kaewsnod2022a}.	
	
	In this work, we set the current quark mass for the up ($u$) and down ($d$) quarks to 5 MeV.
	During the calculation, we assume that all external quark legs are on-shell, meaning their momenta satisfy the condition:
	\begin{gather}
		p_i^2 = {p_i'}^2 = m^2,
	\end{gather}
	where $p_i$ and $p_i'$ represent the incoming and outgoing quark momenta, respectively.
	
	The meson-loop integral contains a severe ultraviolet divergence.
	Power counting for a large loop momentum $\ell$ demonstrates that the integrand behaves proportionally to $\ell^3 \ell^4 / \ell^6 = \ell$, meaning the integral diverges quadratically:
	\begin{gather}
		\int_0^\Lambda d\ell\ \frac{\ell^3\ell^4}{\ell^6} = \int_0^\Lambda d\ell\ \ell \sim \Lambda^2.
	\end{gather}
	To successfully remove both the quadratic and logarithmic divergences, we employ an extended Pauli-Villars regularization scheme \cite{PauliVillars1949, ItzyksonZuber1980}.
	This technique replaces each standard propagator with a regulated combination containing two auxiliary masses, $\Lambda_1$ and $\Lambda_2$.
	For a generic propagator with mass $M$, the replacement is performed as follows:
	\begin{alignat}{1}
		\frac{1}{\ell^2-M^2} \to \frac{1}{\ell^2-M^2} + \frac{a}{\ell^2-\Lambda_1^2} + \frac{b}{\ell^2-\Lambda_2^2}.
	\end{alignat}
	The coefficients $a$ and $b$ are specifically chosen to cancel out the unwanted powers of $\ell^2$ in the numerator, which yields:
	\begin{alignat}{1}
		a = -\frac{\Lambda_2^2-M^2}{\Lambda_2^2-\Lambda_1^2}, \quad b = \frac{\Lambda_1^2-M^2}{\Lambda_2^2-\Lambda_1^2}.
	\end{alignat}
	
	While the meson-loop process strictly requires this regularization, the non-local exchange mechanism of the meson-in-flight diagram does not naturally contain severe ultraviolet divergences. 
	Complete calculation details are provided in Appendix \ref{sec:MC}.

	\section{\label{sec:Result}Results and Discussion}
	In this section, we present the numerical results for the electroproduction helicity amplitudes $A_{1/2}$, $A_{3/2}$, and $S_{1/2}$ of the $p\gamma^* \to N(1680)$ and $p\gamma^* \to N(1720)$ transitions. To determine the spatial wave functions of these resonances, we use a harmonic oscillator basis with a fixed length parameter of 400 MeV.
	The proton wave function was determined beforehand by fitting its electric form factor, restricting its configuration to the $L=0$ state.
	To extract the internal structure of the excited states, we simultaneously fit the $N^*$ spatial wave function components ($\psi^S_{N^*,2}$ and $\psi^{\lambda/\rho}_{N^*,2}$) to the experimental data.
	
	To separate the physical mechanisms, we display the individual contributions: the quark core (QC), meson-in-flight (MF), and meson-loop (MC) processes. Additionally, to test if the mixed-symmetry spatial configuration is necessary, we compare our full model results (solid lines), which include both symmetric and mixed-symmetric $L=2$ components, against a restricted model (dashed lines, labeled "sym") where the $N^*$ wave functions are limited to only the symmetric $L=2$ state.
	All extracted configuration-mixing parameters ($B$, $C$) in Eq.~\eqref{eq:baryon WF} and harmonic oscillator expansion coefficients in Eq.~\eqref{eq:spatial WF} for the proton, $N(1680)$, and $N(1720)$ are summarized in Table~\ref{tab:wf_coeff}.
	
	\subsection{The $N(1680)$ Resonance}
	\begin{figure}[htbp!]
		\centering
		\includegraphics[width=0.38\textwidth]{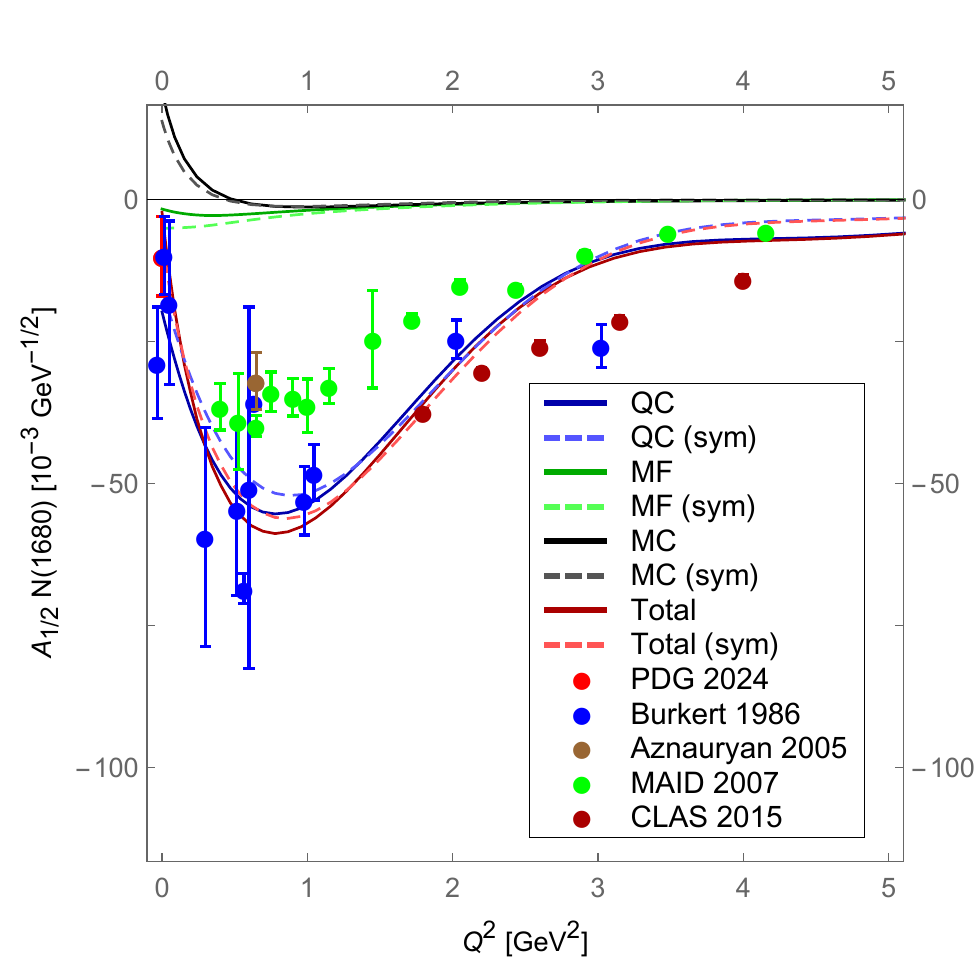}
		\includegraphics[width=0.38\textwidth]{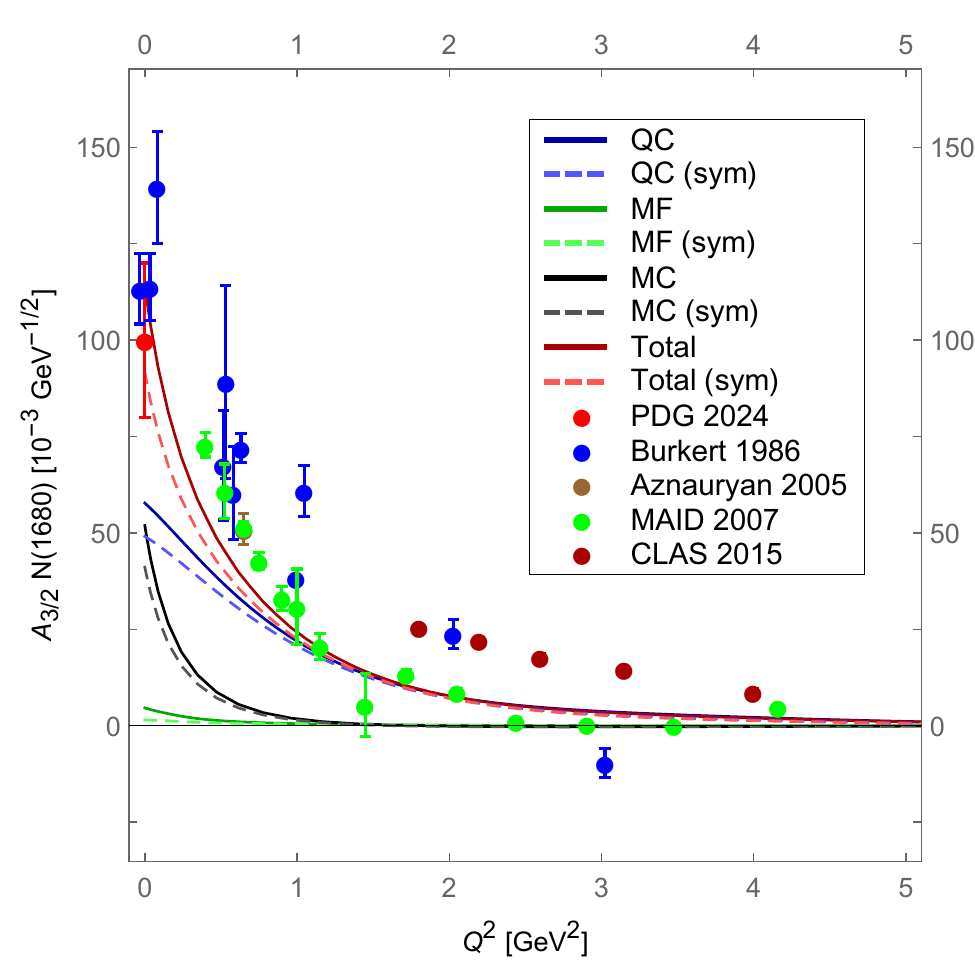}
		\includegraphics[width=0.38\textwidth]{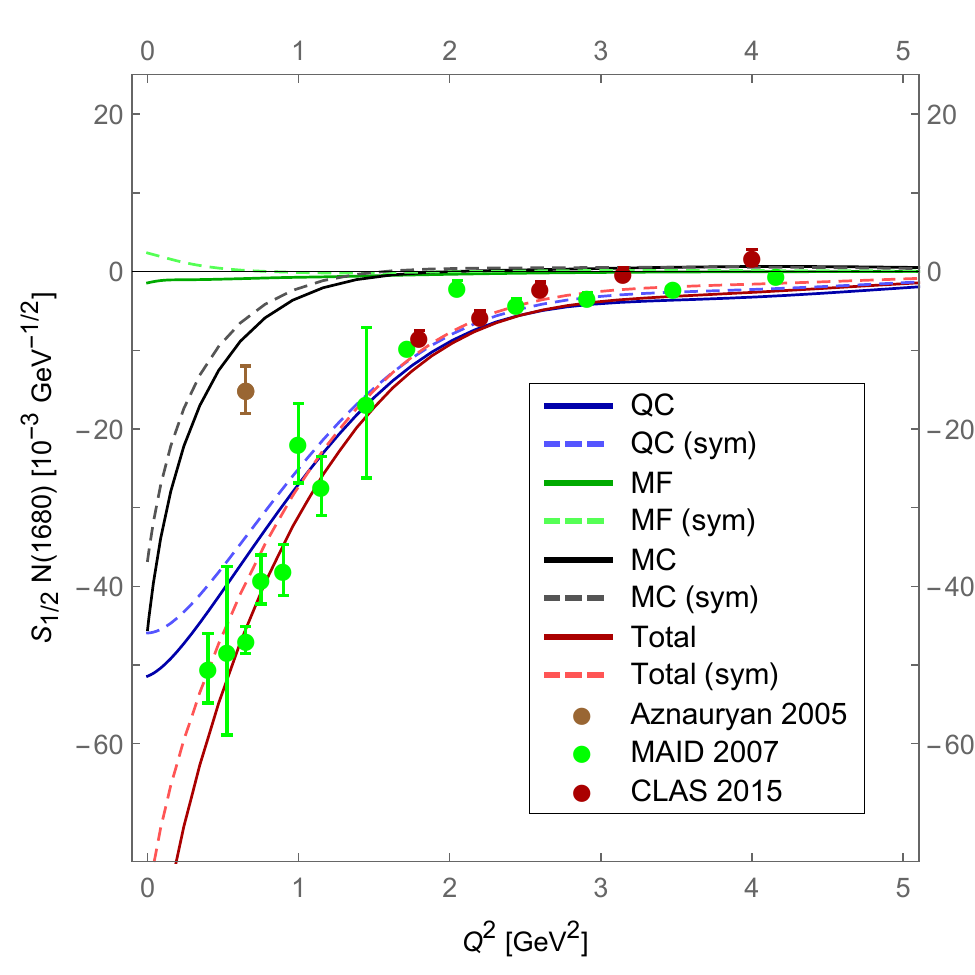}
		\caption{Helicity amplitudes for the $p\gamma^* \to N(1680)$ transition as functions of $Q^2$, compared with experimental data. From top to bottom, the panels show $A_{1/2}$, $A_{3/2}$, and $S_{1/2}$. The solid curves correspond to the full model including both symmetric and mixed-symmetric $L=2$ components, while the dashed curves (``sym'') are derived by including only the symmetric $L=2$ component. The blue, green, and black curves represent the quark-core, meson-in-flight, and meson-loop contributions, respectively, and the red curves show the total results. Experimental data are taken from Ref.~\cite{Navas2024, Burkert1986, Aznauryan2005, Drechsel2007, Aznauryan2015}.}
		\label{fig:N1680}
	\end{figure}
	
	We have fitted the experimental data in two models: (i) The spatial wave function of the $N(1680)$ is restricted to be symmetric; (ii) the spatial wave function of the $N(1680)$ is allowed including both the symmetric and mixed-symmetric components. The corresponding expansion coefficients of the two models are listed in Table~\ref{tab:wf_coeff}. Figure~\ref{fig:N1680} shows the $Q^2$ dependence of the transverse ($A_{1/2}$, $A_{3/2}$) and longitudinal ($S_{1/2}$) helicity amplitudes for the $N(1680)$ resonance. As shown in the figure, the quark-core (QC) contribution dominates the transition dynamics at moderate to high momentum transfers. The inclusion of the mixed-symmetric component slightly affects the fitting results. The amplitudes derived from the full configuration are very close to those from the restricted symmetric-only model, where the spatial wave function of the $N(1680)$ consists of 75\% ($B=0.868$) of the symmetric state and 25\% ($C=-0.497$) of the mixed-symmetric state in the full configuration. 
	
	Although the fit yields a 25\% mixed-symmetric admixture, the resulting helicity amplitudes remain very similar to those of the purely symmetric case. This may suggest that the symmetric $L=2$ configuration likely dominates the $N(1680)$ spatial wave function. At low $Q^2$, the experimental data for the $A_{1/2}$ amplitude split into two distinct trends, making it difficult to tightly constrain the configuration mixing from $A_{1/2}$ alone. For the $A_{3/2}$ and $S_{1/2}$ amplitudes, however, the inclusion of the mixed-symmetric component leads to only minor variations and does not noticeably improve the agreement with the data. While a limited mixed-symmetric component cannot be ruled out, the symmetric $L=2$ configuration appears to be the primary component since the symmetric-only approximation provides a reasonable description of the $N(1680)$ transition amplitudes.
	
	\subsection{The $N(1720)$ Resonance}
	\begin{figure}[htbp!]
		\centering
		\includegraphics[width=0.4\textwidth]{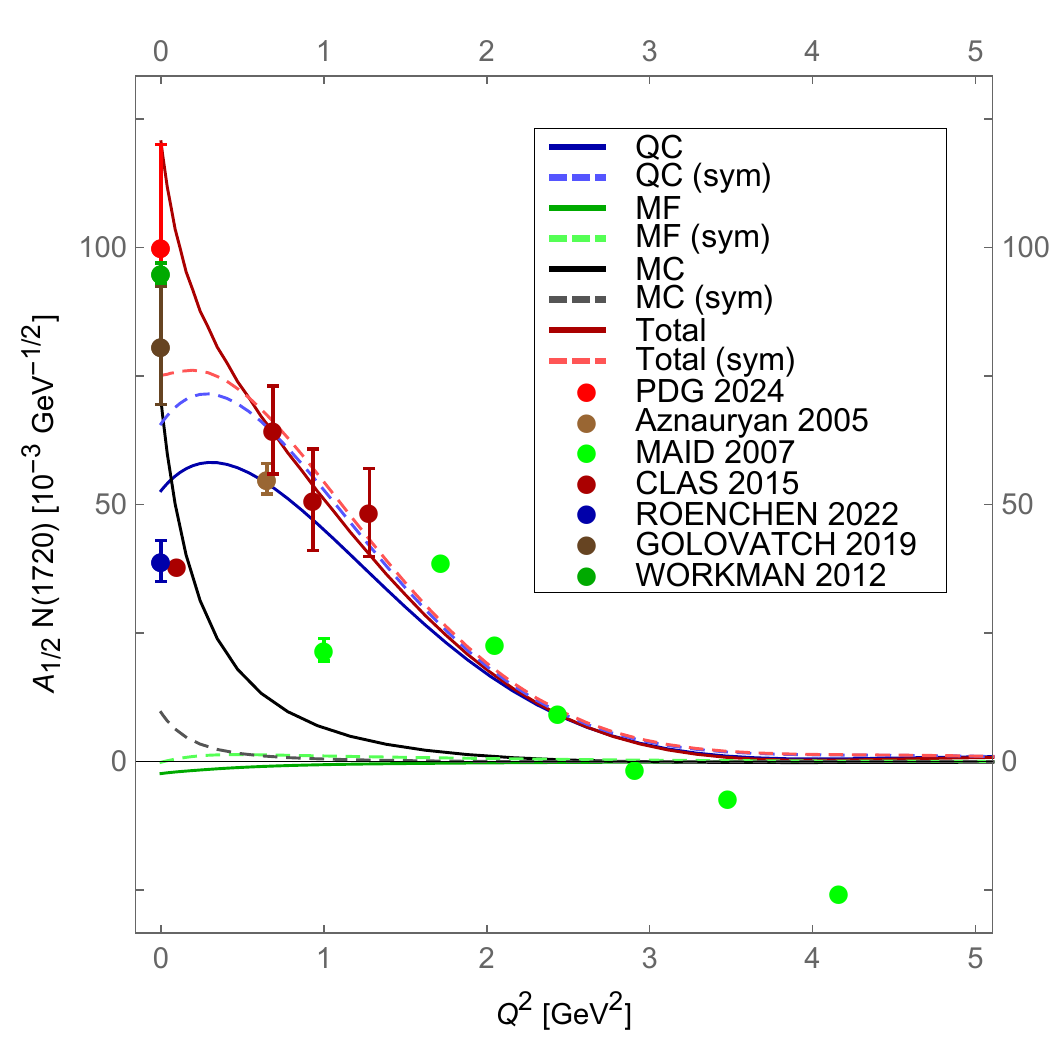}
		\includegraphics[width=0.4\textwidth]{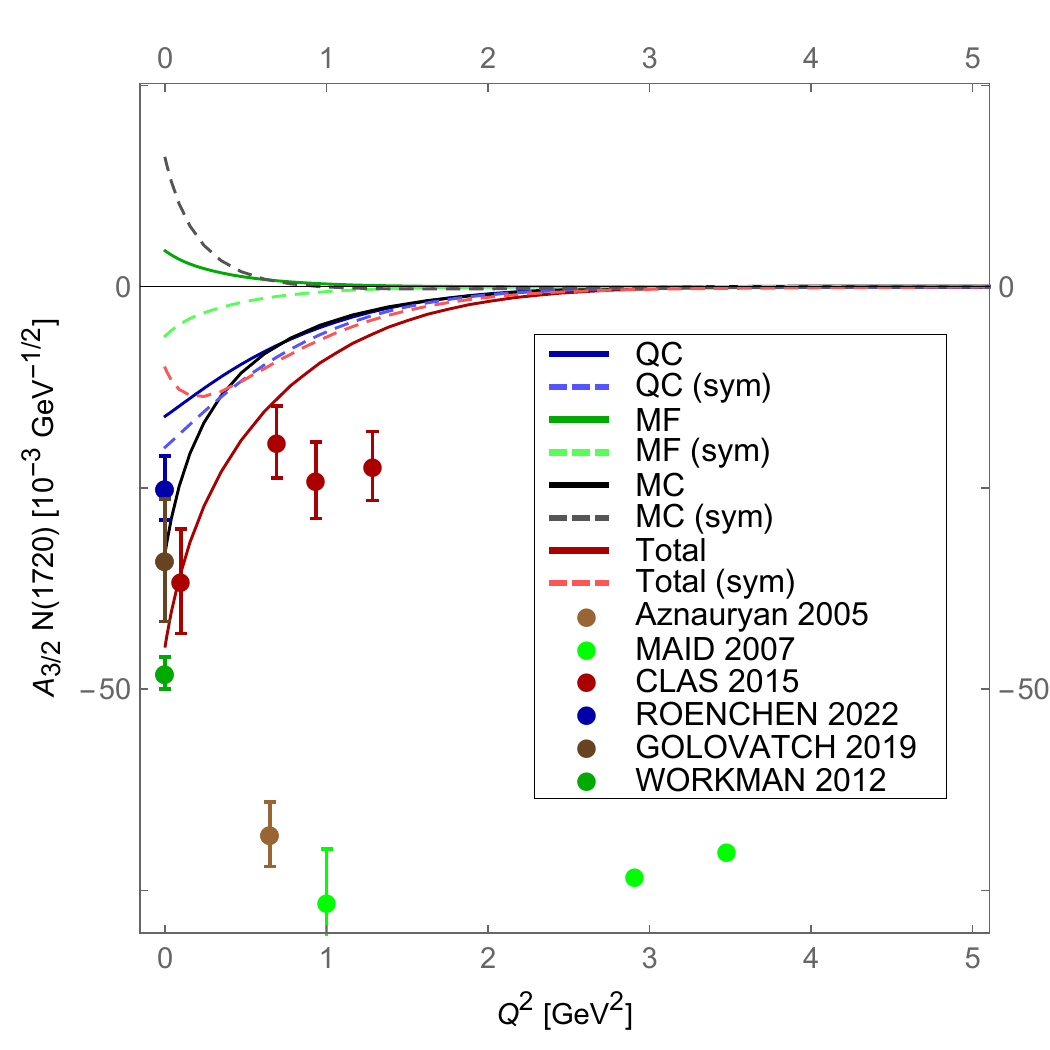}
		\includegraphics[width=0.4\textwidth]{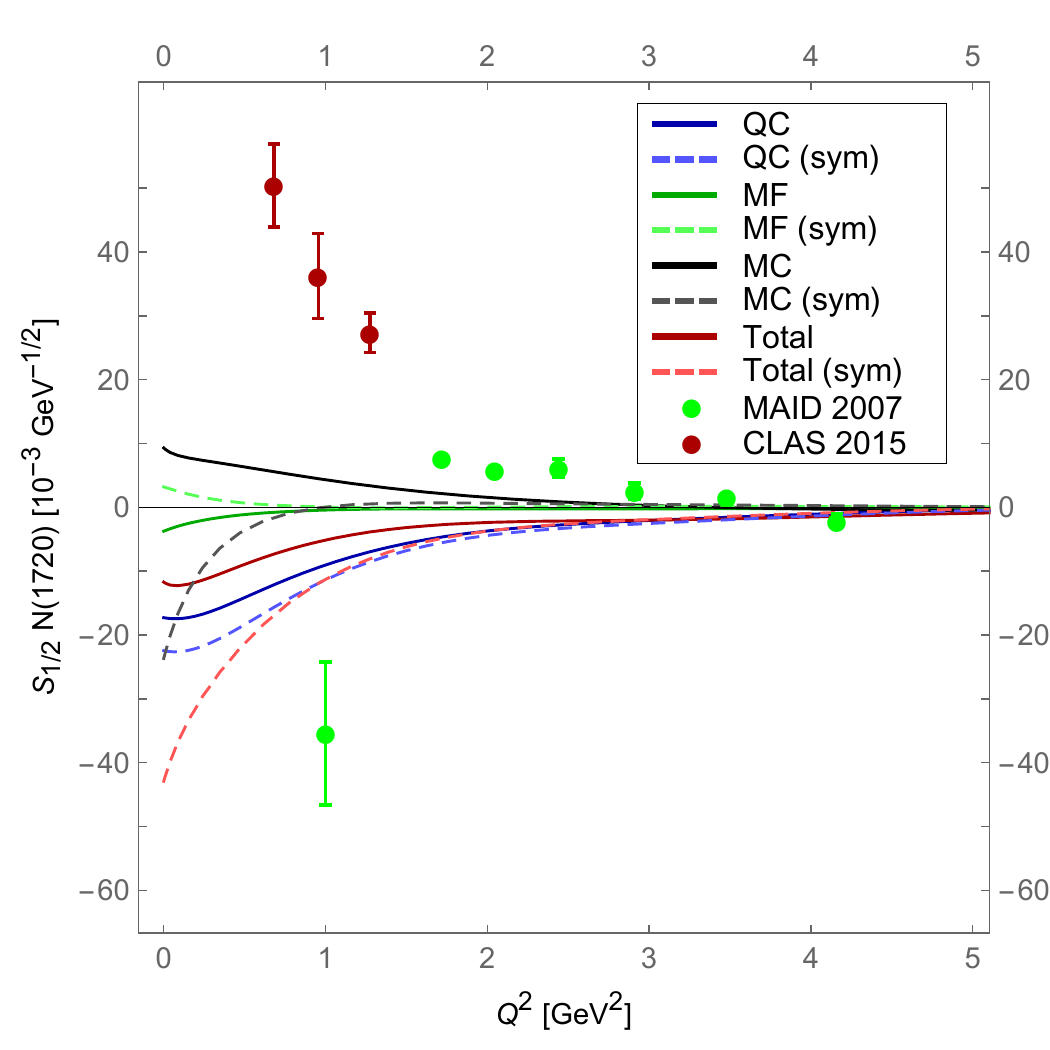}
		\caption{Helicity amplitudes for the $p\gamma^* \to N(1720)$ transition as functions of $Q^2$, compared with experimental data \cite{Navas2024, Aznauryan2005, Drechsel2007, Aznauryan2015, Roenchen2022, Golovatch2019, Workman2012}. From top to bottom, the panels show $A_{1/2}$, $A_{3/2}$, and $S_{1/2}$. Other curve conventions are the same as in Fig.~\ref{fig:N1680}.}
		\label{fig:N1720}
	\end{figure}
	The helicity amplitudes for the $N(1720)$ resonance are shown in Figure~\ref{fig:N1720}. Unlike the $N(1680)$ state, the $N(1720)$ strictly requires both the mixed-symmetric and symmetric $L=2$ spatial components to match the experimental data. 
	Our fit for the $N(1720)$ full model yields a wave function consisting of 53\% ($B=0.726$) of the symmetric state and 47\% ($C=0.688$) of the mixed-symmetric state (see Table~\ref{tab:wf_coeff} for the full set of expansion coefficients).
	
	This nearly equal mixture highlights the complex nature of the $N(1720)$ and is most evident in the $A_{1/2}$ amplitude (Fig.~\ref{fig:N1720}(a)). For the meson cloud contributions, the loop-meson process containing the mixed-symmetry state (MC) fits the data much better than the purely symmetric constraint (MC (sym)). This improvement brings the total transition amplitude much closer to the experimental data.
	
	Despite these improvements, some kinematic regions remain difficult to reproduce. In the $A_{3/2}$ amplitude (Fig.~\ref{fig:N1720}(b)), our model does not fully describe the highly negative data points below $-0.050$ GeV$^{-1/2}$, such as the values provided by Aznauryan (2005) and MAID (2007).
	
	Finally, the behavior of the longitudinal amplitude $S_{1/2}$ (Fig.~\ref{fig:N1720}(c)) shows an important limitation of the fit. The model predicts a downward trend into negative values, rather than moving toward the positive region. This behavior is caused by the global phase constraint among the three helicity amplitudes ($A_{1/2}$, $A_{3/2}$, and $S_{1/2}$). By optimizing the fit for the $A_{1/2}$ and $A_{3/2}$ amplitudes, the $S_{1/2}$ amplitude is mathematically forced into the negative region.
	
	\section{Summary}
	In summary, our simultaneous fitting to the transverse ($A_{1/2}$, $A_{3/2}$) and longitudinal ($S_{1/2}$) helicity amplitudes suggests that the $N(1680)$ and $N(1720)$ resonances have very different internal spatial structures though both are $L=2$ excited states. The $N(1680)$ is likely dominated by the symmetric $L=2$ excitation, while the $N(1720)$ resonance exhibits a more mixed internal structure, requiring a nearly equal combination of symmetric and mixed-symmetric $L=2$ components to reproduce the low-$Q^2$ data.

	\begin{table*}[tp!]
	\caption{Fitted configuration-mixing parameters ($B$, $C$) in Eq.~\eqref{eq:baryon WF} and harmonic oscillator expansion coefficients in Eq.~\eqref{eq:spatial WF} for the proton ($N = 0, 2, \dots, 10$) and the $N(1680)$ and $N(1720)$ resonances ($N = 2, 4, \dots, 12$).}
	\label{tab:wf_coeff}
		\begin{ruledtabular}
			\begin{tabular}{llccccccccc}
				State & Model & $B$ & $C$ & Coeff. & $N=0\ (2)$ & $N=2\ (4)$ & $N=4\ (6)$ & $N=6\ (8)$ & $N=8\ (10)$ & $N=10\ (12)$ \\
				\hline
				$p$ & $L=0$ & --- & --- & $a_N$ & $0.930$ & $-0.007$ & $0.254$ & $0.235$ & $0.116$ & $-0.004$ \\
				\hline
				$N(1680)$ & Full & $0.868$ & $-0.497$ & $b_N$ & $0.900$ & $-0.369$ & $0.140$ & $0.173$ & $0.069$ & $0.018$ \\
				& & & & $c_N$ & $0.845$ & $-0.513$ & $-0.015$ & $-0.114$ & $-0.099$ & $0.016$ \\
				& Sym & $1$ & $0$ & $b_N$ & $0.968$ & $-0.251$ & $-0.006$ & $0.012$ & $0.007$ & $0.017$ \\
				\hline
				$N(1720)$ & Full & $0.726$ & $0.688$ & $b_N$ & $-0.559$ & $0.513$ & $0.217$ & $0.369$ & $0.488$ & $-0.066$ \\
				& & & & $c_N$ & $0.567$ & $-0.048$ & $0.454$ & $0.507$ & $0.311$ & $0.342$ \\
				& Sym & $1$ & $0$ & $b_N$ & $-0.809$ & $0.546$ & $-0.114$ & $-0.040$ & $0.150$ & $-0.098$ \\
			\end{tabular}
		\end{ruledtabular}
	\end{table*}
	
	\section*{ACKNOWLEDGMENTS}
	This research has received funding support from the  National Science Research and Innovation Fund (NSRF) via the Program Management Unit for Human Resources \& Institutional Development, Research and Innovation [grant number B05F640055]. A. K. acknowledges the support of Suranaree University of Technology (SUT) (Full-time61/19/2565). Y. Y. and A. L. acknowledge the support of  (i) SUT, (ii) Thailand Science Research and Innovation (TSRI), and (iii) NSRF, project no. 204211.
	
	\appendix
	
	\section{\label{sec:MC}Meson-loop diagram calculation}
	Accordingly, each propagator factor in the loop is replaced by the regulated combination. Schematically,
	\begin{alignat}{3}\label{PV}
		&\frac{1}{x^2-m_\pi^2}\cdot\frac{1}{y^2-m^2}\cdot\frac{1}{z^2-m_\pi^2}\nonumber\\
		\xrightarrow{\mathrm{PV}}\quad&\left( \frac{A_1}{X_1}-\frac{A_2}{X_2}+\frac{A_3}{X_3}\right)\left( \frac{B_1}{Y_1}-\frac{B_2}{Y_2}+\frac{B_3}{Y_3}\right)\nonumber\\
		&\times\left( \frac{A_1}{Z_1}-\frac{A_2}{Z_2}+\frac{A_3}{Z_3}\right)\nonumber\\
		=\ \quad&\, \sum_{a,b,c=1}^{3}\frac{(-1)^{a+b+c+1}A_aB_bA_c}{X_aY_bZ_c}\nonumber\\
		\equiv\ \quad&\, \sum_{a,b,c=1}^{3}\frac{C_{abc}}{X_aY_bZ_c},
	\end{alignat}
	where $C_{abc}=(-1)^{a+b+c+1}A_aB_bA_c$. Based on the meson-loop transition in Eq.~\eqref{eq:TMC}, we assign the specific momenta to the propagators: $x = \ell$ and $z = \ell + k$ for the pions, and $y = p_1 - \ell$ for the intermediate quark. For compactness, we define the regularized denominators as:
	\begin{alignat}{2}
		X_1 &= \ell^2 - m_\pi^2, 
		&\qquad A_1 &= 1, \nonumber\\
		X_2 &= \ell^2 - \Lambda_1^2, 
		&\qquad A_2 &= \frac{\Lambda_2^2 - m_\pi^2}{\Lambda_2^2 - \Lambda_1^2}, \nonumber\\
		X_3 &= \ell^2 - \Lambda_2^2, 
		&\qquad A_3 &= \frac{\Lambda_1^2 - m_\pi^2}{\Lambda_2^2 - \Lambda_1^2}, \nonumber\\
		Y_1 &= (p_1-\ell)^2 - m^2, 
		&\qquad B_1 &= 1, \nonumber\\
		Y_2 &= (p_1-\ell)^2 - \Lambda_1^2, 
		&\qquad B_2 &= \frac{\Lambda_2^2 - m^2}{\Lambda_2^2 - \Lambda_1^2}, \nonumber\\
		Y_3 &= (p_1-\ell)^2 - \Lambda_2^2, 
		&\qquad B_3 &= \frac{\Lambda_1^2 - m^2}{\Lambda_2^2 - \Lambda_1^2}, \nonumber\\
		Z_1 &= (\ell+k)^2 - m_\pi^2, 
		&\qquad & \nonumber\\
		Z_2 &= (\ell+k)^2 - \Lambda_1^2, 
		&\qquad & \nonumber\\
		Z_3 &= (\ell+k)^2 - \Lambda_2^2. 
	\end{alignat}
	
	To evaluate the momentum integral, we apply the Feynman parametrization to combine the three regularized denominators using parameters $u_1, u_2$, and $u_3$ (with $u_1+u_2+u_3=1$). By completing the square in the combined denominator, we shift the internal loop momentum $\ell$ to a new integration variable:
	\begin{alignat}{2}
		\ell' = \ell - (u_1 + u_3)p_1 -u_3k.
	\end{alignat}
	Upon expanding the numerator in terms of the shifted momentum $\ell'$, we can discard terms containing odd powers of $\ell'$ as they vanish under symmetric integration. The regulated transition amplitude $\Gamma$ is thus expressed purely as a polynomial in $(\ell')^2$, leading to a finite linear combination of standard scalar integrals:
	\begin{alignat}{2}\label{}
		\Gamma(Q^2)= F_0I_0+F_2I_2+F_4I_4,
	\end{alignat}
	where the coefficients $F_n$ collect the Dirac-algebra structures, external momenta, and kinematic prefactors corresponding to the $(\ell')^0$, $(\ell')^2$, and $(\ell')^4$ terms. The combined denominator takes the form $((\ell')^2 - \Delta_{abc})^3$, where the effective shifted mass squared is given by
	\begin{alignat}{2}\label{}
		\Delta_{abc} = m^2 (-u_2 + u_2^2) + u_1 u_3 Q^2 + u_1 m_a^2 + u_2 M_b^2 + u_3 m_c^2.
	\end{alignat}
	Here, the mass assignments corresponding to the PV regulators are:
	\begin{alignat}{4}\label{}
		&m_1&&=m_\pi,\qquad&m_2&=\Lambda_1,\qquad&m_3&=\Lambda_2,\nonumber\\
		&M_1&&=m,&M_2&=\Lambda_1,\qquad&M_3&=\Lambda_2.
	\end{alignat}
	We obtain the standard scalar integrals $I_0$, $I_2$, and $I_4$ below:
	\begin{widetext}
		\begin{alignat}{2}
			&I_0&&=\sum_{a,b,c=1}^{3}C_{abc}\int_0^\Lambda \frac{d^4\ell'}{(2\pi)^4}\frac{2!}{{((\ell')^2-\Delta_{abc})^3}}\nonumber\\
			&&&=\lim\limits_{\Lambda\to \infty}\lim\limits_{\Lambda_1\to \infty}\lim\limits_{\Lambda_2\to \infty}\sum_{a,b,c=1}^{3}C_{abc}\left[ -\frac{i\Lambda^4}{16 \pi ^2 \Delta_{abc} \left(\Delta_{abc}+\Lambda^2\right)^2}\right] \nonumber\\
			&&&=-\frac{i}{16 \pi ^2(u_2^2m^2 + u_1 u_3 Q^2 + (u_1+u_3)m_\pi^2)},\\\nonumber\\
			&I_2&&=\sum_{a,b,c=1}^{3}C_{abc}\int_0^\Lambda \frac{d^4\ell'}{(2\pi)^4}\frac{2!\,(\ell')^2}{{((\ell')^2-\Delta_{abc})^3}}\nonumber\\
			&&&=\lim\limits_{\Lambda\to \infty}\lim\limits_{\Lambda_1\to \infty}\lim\limits_{\Lambda_2\to \infty}\sum_{a,b,c=1}^{3}C_{abc}\left[-\frac{3 i}{16 \pi ^2}+\frac{i \ln \left(\Lambda^2\right)}{8 \pi ^2}-\frac{i \ln (\Delta_{abc} )}{8 \pi ^2}\right] \nonumber\\
			&&&=\lim\limits_{\Lambda\to \infty}\lim\limits_{\Lambda_1\to \infty}\lim\limits_{\Lambda_2\to \infty}\left(-0+0- \sum_{a,b,c=1}^{3}\left[-\frac{i C_{abc}\ln (\Delta_{abc} )}{8 \pi ^2}\right]\right) \nonumber\\
			&&&=\lim\limits_{\Lambda_1\to \infty}\lim\limits_{\Lambda_2\to \infty}\sum_{a,b,c=1}^{3}\left[-\frac{i C_{abc}\ln (\Delta_{abc} )}{8 \pi ^2}\right] \nonumber\\
			&&&=\lim\limits_{\Lambda_2\to \infty}\left[\lim\limits_{\Lambda_1\to \infty}\frac{i \left(m^2-\Lambda_2^2\right) \left(m_\pi^2-\Lambda_2^2\right)^2}{8 \pi ^2 \left(\Lambda_1^2-\Lambda_2^2\right)^3}\ln(\Lambda_1^2)\right] +\lim\limits_{\Lambda_1\to \infty}\left[\lim\limits_{\Lambda_2\to \infty}\frac{i \left(m^2-\Lambda_1^2\right) \left(m_\pi^2-\Lambda_1^2\right)^2}{8 \pi ^2 \left(\Lambda_1^2-\Lambda_2^2\right)^3}\ln(\Lambda_2^2)\right] \nonumber\\
			&&&\qquad+\lim\limits_{\Lambda_1\to \infty}\lim\limits_{\Lambda_2\to \infty}\left[\frac{i}{8 \pi ^2}\ln\left( \frac{u_1u_2u_3}{(u_1+u_2)(u_1+u_3)(u_2+u_3)(m^2 u_2^2 + m_\pi^2 (u_1 + u_3) + u_1 u_3 Q^2)}\right) \right] \nonumber\\
			&&&=\lim\limits_{\Lambda_2\to \infty}\left[ 0\right] +\lim\limits_{\Lambda_1\to \infty}\left[ 0\right]+\frac{i}{8 \pi ^2}\ln\left( \frac{u_1u_2u_3}{(u_1+u_2)(u_1+u_3)(u_2+u_3)(m^2 u_2^2 + m_\pi^2 (u_1 + u_3) + u_1 u_3 Q^2)}\right) \nonumber\\
			&&&=\frac{i}{8 \pi ^2}\ln\left( \frac{u_1u_2u_3}{(u_1+u_2)(u_1+u_3)(u_2+u_3)(m^2 u_2^2 + m_\pi^2 (u_1 + u_3) + u_1 u_3 Q^2)}\right),\\\nonumber\\
			&I_4&&=\sum_{a,b,c=1}^{3}C_{abc}\int_0^\Lambda \frac{d^4\ell'}{(2\pi)^4}\frac{2!\,(\ell')^4}{{((\ell')^2-\Delta_{abc})^3}}\nonumber\\
			&&&=\lim\limits_{\Lambda\to \infty}\lim\limits_{\Lambda_1\to \infty}\lim\limits_{\Lambda_2\to \infty}\sum_{a,b,c=1}^{3}C_{abc}\left[-\frac{9 i \Delta_{abc} }{16 \pi ^2}+\frac{3 i \Delta_{abc} \ln(\Lambda^2)}{8 \pi ^2}-\frac{i\Lambda^2}{8 \pi ^2}-\frac{3 i \Delta_{abc}\ln (\Delta_{abc})}{8 \pi ^2}\right] \nonumber\\
			&&&=\lim\limits_{\Lambda\to \infty}\lim\limits_{\Lambda_1\to \infty}\lim\limits_{\Lambda_2\to \infty}\left[-0+0-0-\sum_{a,b,c=1}^{3}C_{abc}\left(\frac{3 i \Delta_{abc}\ln (\Delta_{abc})}{8 \pi ^2}\right)\right] \nonumber\\
			&&&=-\lim\limits_{\Lambda_1\to \infty}\lim\limits_{\Lambda_2\to \infty}\sum_{a,b,c=1}^{3}C_{abc}\left(\frac{3 i \Delta_{abc}\ln (\Delta_{abc})}{8 \pi ^2}\right) \nonumber\\
			&&&=\qquad\lim\limits_{\Lambda_2\to \infty}\left[\lim\limits_{\Lambda_1\to \infty}\frac{3i(m^2 (-1 + u_2) u_2 + (u_2 + u_3) \Lambda_1^2 + u_1 (u_3 Q^2 + \Lambda_1^2)) (m^2 - \Lambda_2^2) (m_\pi^2 - \Lambda_2^2)^2}{8 \pi^2 (\Lambda_1^2-\Lambda_2^2)^3}\ln (\Lambda_1^2)\right] \nonumber\\
			&&&\qquad-\lim\limits_{\Lambda_1\to \infty}\left[\lim\limits_{\Lambda_2\to \infty}\frac{3i(m^2 (-1 + u_2) u_2 + (u_2 + u_3)\Lambda_2^2 +u_1 (u_3 Q^2 + \Lambda_2^2))(m^2 - \Lambda_1^2) (m_\pi^2 -\Lambda_1^2)^2}{8 \pi^2 (\Lambda_1^2-\Lambda_2^2)^3}\ln (\Lambda_2^2)\right] \nonumber\\
			&&&\qquad+\left[\frac{3i(m^2 (u_2-1) u_2+u_1 u_3 Q^2)}{8\pi^2}\ln\left( \frac{u_1 u_2 u_3}{(u_1+u_2) (u_1+u_3) (u_2+u_3)}\right) \right. \nonumber\\
			&&&\qquad\qquad-\left.\frac{3i(m^2 u_2^2+m_\pi^2 (u_1+u_3)+u_1u_3 Q^2)}{8\pi^2} \ln(m^2 u_2^2+m_\pi^2 (u_1+u_3)+u_1u_3 Q^2)\right]\nonumber\\
			&&&=\qquad\lim\limits_{\Lambda_2\to \infty}\left[0\right]-\lim\limits_{\Lambda_1\to \infty}\left[0\right]\nonumber\\
			&&&\qquad+\left[\frac{3i(m^2 (u_2-1) u_2+u_1 u_3 Q^2)}{8\pi^2}\ln\left( \frac{u_1 u_2 u_3}{(u_1+u_2) (u_1+u_3) (u_2+u_3)}\right) \right. \nonumber\\
			&&&\qquad\qquad-\left.\frac{3i(m^2 u_2^2+m_\pi^2 (u_1+u_3)+u_1u_3 Q^2)}{8\pi^2} \ln(m^2 u_2^2+m_\pi^2 (u_1+u_3)+u_1u_3 Q^2)\right]\nonumber\\
			&&&=\frac{3i}{8\pi^2}\left[(m^2 (u_2-1) u_2+u_1 u_3 Q^2)\ln\left( \frac{u_1 u_2 u_3}{(u_1+u_2) (u_1+u_3) (u_2+u_3)}\right) \right. \nonumber\\
			&&&\qquad\qquad-\left.(m^2 u_2^2+m_\pi^2 (u_1+u_3)+u_1u_3 Q^2)\ln(m^2 u_2^2+m_\pi^2 (u_1+u_3)+u_1u_3 Q^2)\right].
		\end{alignat}
	\end{widetext}
	Here we used the standard limit results for the PV-regulated integrals and the identity
	\begin{alignat}{4}
		&\lim\limits_{x\to\infty}\frac{\ln(x)}{x}=0.
	\end{alignat}
	In $I_2$ and $I_4$, we assume that $\Lambda_1\gg\Lambda_2$ for
	\begin{alignat*}{4}
		\lim\limits_{\Lambda_2\to \infty}\left[\lim\limits_{\Lambda_1\to \infty}f[\Lambda_1,\Lambda_2]\right]
	\end{alignat*}
	and $\Lambda_2\gg\Lambda_1$ for
	\begin{alignat*}{4}
		\lim\limits_{\Lambda_1\to \infty}\left[\lim\limits_{\Lambda_2\to \infty}f[\Lambda_1,\Lambda_2]\right].
	\end{alignat*}

	\bibliographystyle{unsrtnat}
	\bibliography{bibtex}
	
\end{document}